\documentclass[sigconf]{acmart}

\usepackage{amsmath}
\usepackage{graphicx}
\graphicspath{{figures/}}
\usepackage{textcomp}
\usepackage{booktabs}
\usepackage{array}
\usepackage{tabularx}
\usepackage{hyperref}

\usepackage{multirow}

\usepackage[most]{tcolorbox}
\usepackage{listings}
\usepackage{xcolor}

\lstdefinestyle{alertCodeStyle}{
  basicstyle=\ttfamily\small,
  breaklines=true,
  columns=fullflexible,
  keepspaces=true,
  showstringspaces=false,
  frame=none
}

\newtcolorbox{alertbox}[1][]{
  colback=gray!5,
  colframe=black!65,
  boxrule=0.6pt,
  arc=2pt,
  left=6pt,
  right=6pt,
  top=6pt,
  bottom=6pt,
  title=#1,
  fonttitle=\bfseries,
  colbacktitle=gray!15,
  coltitle=black
}

\setcopyright{none}
\renewcommand\footnotetextcopyrightpermission[1]{}
\acmConference[KDD '27]{ACM SIGKDD Conference on Knowledge Discovery and Data Mining}{August 2027}{San Jose, CA, USA}
\acmYear{2027}

\title{RuleDiag: Multi-Agent Microservice Alert Diagnosis Guided by Executable Rules}

\makeatletter
\newcommand{\sharedauthornote}[1]{%
  \g@addto@macro\@authornotes{%
    \stepcounter{footnote}\footnotetext{#1}}%
}
\makeatother

\author{%
  Jianjin Tang\textsuperscript{1,*},
  Shenglin Zhang\textsuperscript{1,\textdagger},
  Ziang Chen\textsuperscript{1,*},
  Zhengdan Li\textsuperscript{1},
  Wenwei Gu\textsuperscript{1},
  Yongqian Sun\textsuperscript{1}\protect\\
  Kechun Wang\textsuperscript{2},
  Yaoguo Xi\textsuperscript{2}
}

\affiliation{%
  \institution{%
    \textsuperscript{1}Nankai University\country{China}
    \quad
    \textsuperscript{2}ByteDance, China%
  }
}
\email{%
  \{tangjianjin, 2120240792\}@mail.nankai.edu.cn,
  \{zhangsl, lzd, wwgu, sunyongqian\}@nankai.edu.cn,
  \{wangkechun,xiyaoguo\}@bytedance.com%
}
\renewcommand{\shortauthors}{Tang et al.}
\sharedauthornote{Work done during an internship at ByteDance.}
\sharedauthornote{Corresponding author.}

\begin{document}

\begin{abstract}
Production systems use alert rules to monitor service health and notify on-call engineers to troubleshoot and diagnose alerts when predefined conditions are met. These rules encode executable knowledge about monitored entities, metric transformations, temporal conditions, and failure predicates. However, an emitted alert event does not reveal the active trigger branch, representative metric, or degradation onset required for root-cause analysis. Existing methods typically assume that these diagnostic inputs are already known, thereby overlooking the alert knowledge embedded in the rules themselves. We present RuleDiag, a multi-agent framework that grounds executable rule knowledge in runtime observations to construct an event-specific alert anchor. It then uses Topology-Aware Heterogeneous Metric Association (THMA) and controlled parallel investigation to identify alert-relevant evidence and rank root causes. We evaluate RuleDiag on 318 real-world production alerts from a large-scale online service platform. With GPT-5.4 as the backbone model, RuleDiag achieves 0.855 Acc@1 and 0.925 Acc@3, with an average end-to-end diagnosis time of 164.7 seconds. RuleDiag has also been deployed in production for three months, achieving an online Acc@1 of up to 84.3\% and helping on-call engineers reduce their diagnosis time by 50\% on average.
\end{abstract}



\maketitle

\section{Introduction}
\label{sec:intro}

Large-scale Internet applications use microservice architectures in which independently deployed services jointly implement complex business functions~\cite{sun2024art, luo2025observability, jiang2026krca}. To protect service-level agreements and objectives, production systems monitor availability, latency, errors, traffic, and resources through executable alert rules. Real-world alert rules are commonly written in domain-specific languages (DSLs)~\cite{zhang2026promcopilot, yu2025alertguardian}. A rule may combine metric queries, label filters, aggregations, derived expressions, sliding windows, duration constraints, and Boolean predicates. These components do not merely make the rule syntactically complex; they create a semantic gap between an alert rule and an alert event. The rule is a reusable program that specifies what evidence to query and how to decide whether a condition holds. The event is one execution of that program under a particular entity, data, and temporal context. Monitoring platforms commonly emit only a compact event summary, so the active branch, contributing source series, intermediate values, and degradation onset remain hidden.
\begin{figure}[t]
  \centering  \includegraphics[width=\linewidth]{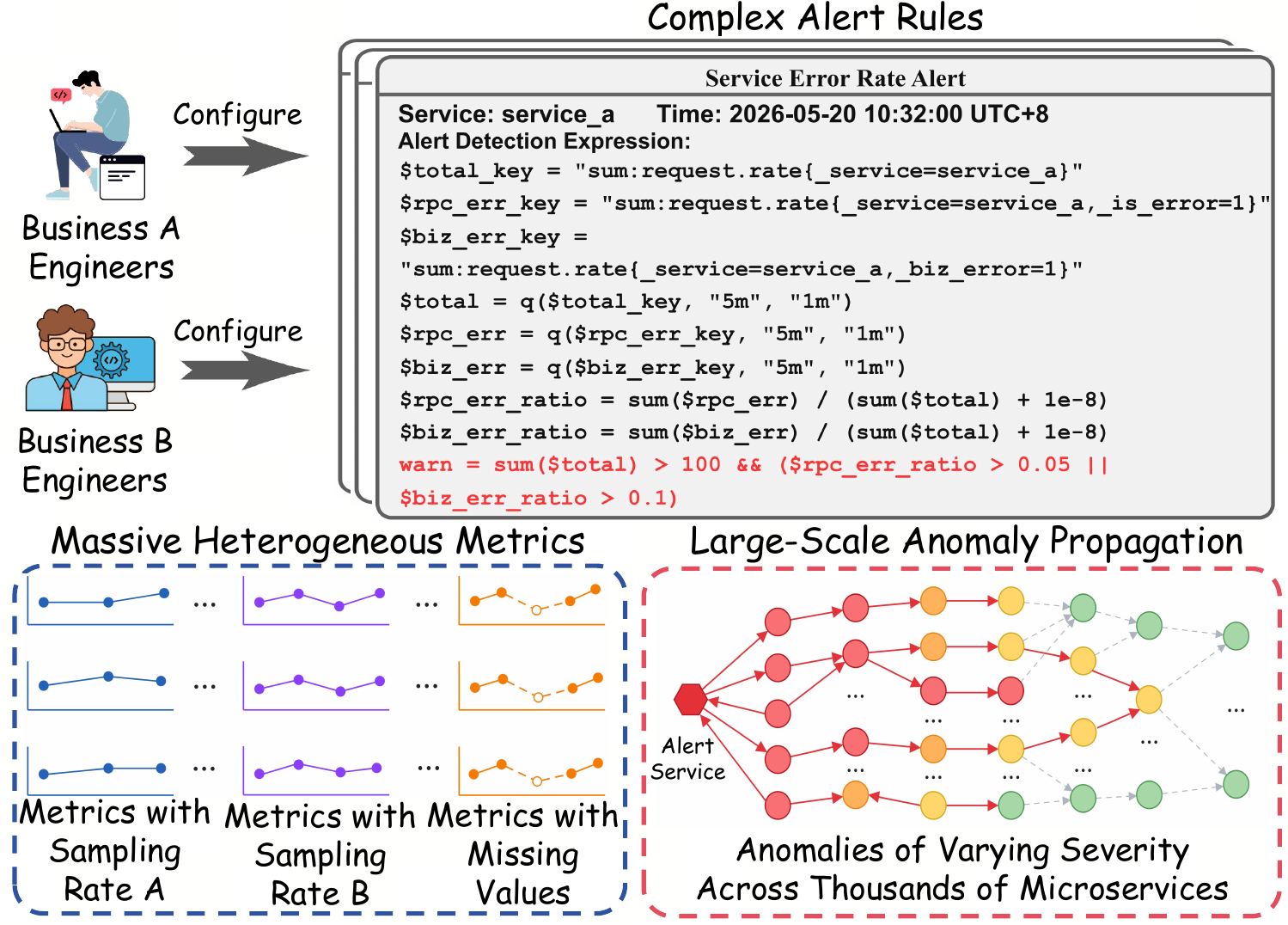}
  \caption{Key challenges of rule-driven microservice alert diagnosis: ambiguous triggers in complex alert rules, sparse evidence among massive heterogeneous metrics, and large-scale anomaly propagation across service dependencies.}
  \label{fig:hooker}
  \vspace{-0.7pt}
\end{figure}

Existing microservice root-cause analysis methods correlate metrics, traces, logs, or multimodal observations to localize failures~\cite{shi2025flowxpert,zhong2026llm,liu2026r,luo2025observability,sun2025interpretable}. Despite their different analytical techniques, most begin after an anomalous metric, request, failure window, or alert event has already been identified~\cite{liu2021microhecl,jiang2026krca,chen2024automatic,jiang2025logpilot}. For a compositional rule, treating every referenced metric as an equally relevant candidate mixes active trigger evidence with inactive branches and intermediate expressions. Static rule parsing is also insufficient: it recovers syntax and operator structure but cannot determine which branch was satisfied in this execution. The missing step is therefore to ground the rule’s operational knowledge in runtime observations and recover an event-specific diagnostic anchor before topology-level RCA begins.

This distinction matters in daily operations. On-call engineers may investigate approximately 30 alert events per day in representative businesses. For each event, they first determine which rule branch fired, which raw or derived metric represents the current degradation, and how far the analysis window should extend. They then follow service dependencies and inspect observations related to that anchor. An incorrect anchor sends every downstream diagnostic step toward irrelevant evidence.

LLMs provide a new opportunity to diagnose DSL-defined alerts across diverse business scenarios. Traditional deep-learning approaches depend on stable feature spaces and historical failure samples, making them difficult to adapt quickly to continuously changing microservice topologies, metric systems, and business alert rules. In contrast, LLMs can understand alert rules constructed by DSLs, metric names, and operational knowledge, and can form, validate, and revise hypotheses as new evidence arrives~\cite{yao2022react,roy2024exploring,wang2024rcagent}. We therefore introduce LLM agents to understand and connect heterogeneous evidence accumulated during an investigation, reason about possible fault propagation, and produce the final diagnosis.

As illustrated in Figure~\ref{fig:hooker}, alerts in a large-scale, multi-business microservice environment are characterized by ambiguous triggers in composite alert rules, massive heterogeneous monitoring metrics, and branching anomaly propagation across service dependencies. These characteristics introduce three fundamental challenges for deploying large language models in alert diagnosis:

\textbf{C1: Complex business alert rules create trigger ambiguity and obscure the event-specific diagnostic anchor.}Business alert rules often combine multiple metrics, temporal windows, and Boolean predicates, while emitted alerts indicate only that the final condition is satisfied. For example, in Figure.~\ref{fig:hooker}, a rule may fire when request volume exceeds 100 and either the RPC-error ratio exceeds 5\% or the business-error ratio exceeds 10\%. However, the alert for \texttt{service\_a} reveals neither which Boolean branch was activated nor the representative metric and anomaly onset time. These elements must therefore be recovered from the rule and runtime observations to construct a diagnosis-ready anomaly anchor.

% \textbf{C1: Complex business alert rules create trigger ambiguity and obscure the event-specific diagnostic anchor.}

% Business alert rules often combine metric queries, derived expressions, temporal windows, and Boolean predicates. When a rule fires, however, the emitted event reveals only that its final condition is satisfied, not which branch triggered it. For example, a rule may fire when the request volume exceeds 100 and either the RPC-error ratio exceeds 5\% or the business-error ratio exceeds 10\%. The resulting event reports only that the rule fired for \texttt{service\_a}, without identifying the active error branch, the metric characterizing the degradation, or its onset time. Before diagnosis can begin, these event-specific elements must therefore be recovered from the rule and runtime observations to construct a diagnosis-ready anomaly anchor.

\textbf{C2: Alert-relevant evidence is sparsely distributed across massive heterogeneous metrics.} Metrics across services vary in sampling intervals and missing-data patterns~\cite{sun2023efficient}. Moreover, each anomalous service may expose hundreds or thousands of metrics, making alert-relevant evidence difficult to identify.

\textbf{C3: A single alert can induce a large anomaly propagation region,} affecting numerous upstream and downstream services. As the region expands, the small subset of alert-relevant anomalous services can be overwhelmed by secondary and unrelated anomalies, substantially increasing the diagnosis time~\cite{wang2023interdependent}.

To address these challenges, we propose RuleDiag, an end-to-end, alert-rule-driven multi-agent framework for alert diagnosis in large-scale, multi-business microservice systems. To address C1, RuleDiag employs a Feature-Guided Alert Grounding (FGAG) that interprets the triggered alert rule using features extracted from observations and runtime metric evidence, thereby constructing a stable alert anchor for subsequent diagnosis. To address C2, RuleDiag applies Topology-Aware Heterogeneous Metric Association (THMA) to associate state changes across heterogeneous metrics under the propagation constraints imposed by service dependency paths, enabling RuleDiag to extract sparse, high-value evidence from massive heterogeneous metrics. To address C3, RuleDiag uses Controlled Multi-Agent Investigation (CMAI), in which an Analysis Controller coordinates parallel Service Analysis Agents over the service topology, bounds the investigation to alert-relevant anomalous services, and aggregates structured cross-service evidence to infer the final root cause.

RuleDiag has been deployed and evaluated in large-scale microservice environment using real production alerts. Section~\ref{sec:evaluation} evaluates its end-to-end diagnosis quality and operational efficiency. The main contributions of this paper are as follows:

\textbf{To the best of our knowledge, RuleDiag is the first end-to-end, alert-rule-driven alert diagnosis framework specifically designed for large-scale, multi-business microservice systems.} Rather than assuming a preselected anomalous metric, RuleDiag directly incorporates production alert rules into the diagnostic workflow and identifies the root cause through a unified analysis pipeline.

\textbf{We propose a controllable collaborative multi-agent diagnostic framework that connects alert grounding, topology-aware evidence association, and controlled investigation in a unified workflow.} FGAG first grounds the triggered rule in runtime observations to recover the active trigger branch, representative metric, and event-specific analysis window, forming a stable alert anchor. Starting from this anchor, CMAI coordinates parallel Service Analysis Agents, while THMA is applied at both the service and metric levels to retain topology-compatible suspicious services and recall alert-relevant local evidence. The resulting structured cross-service evidence is then aggregated to reconstruct anomaly propagation and rank root-cause candidates.

\textbf{We evaluate RuleDiag on 318 real-world production alerts and deploy it across more than 30 business lines in real production environment for over three months.} RuleDiag achieves an Acc@1 of 0.855 and an Acc@3 of 0.925 while maintaining high diagnostic efficiency. In a focused three-month online evaluation, it achieves an Acc@1 of up to 84.3\%. In production, RuleDiag reduces the mean time to diagnosis by 50\% on average.

\section{Background and Motivation}
\label{sec:bg-motivation}

Modern large-scale cloud services operate as complex dependency networks. The platform’s service ecosystem comprises tens of thousands of interconnected microservices that communicate through remote procedure calls (RPCs), message queues, and other mechanisms. Its services span hundreds of business scenarios and support hundreds of millions of daily active users. To ensure system-wide service availability, each business team defines multiple alerting rules for its services using a domain-specific language (DSL), thereby continuously monitoring potential issues that could lead to incidents. When an alert is triggered, on-call engineers must diagnose the underlying problem\cite{chen2024automatic, yu2024survey}. 

Alert diagnosis often begins with an alert event rather than a diagnosis-ready anomalous signal. An alert is the output of an executable rule expressed in a domain-specific language (DSL). Fig.~\ref{fig:hooker} presents an anonymized production-style example named \emph{Service Error Rate Alert}. The alert was triggered for \texttt{service\_a} at \texttt{2026-05-20 10:32:00 UTC+8}. The rule retrieves the service's total request rate, RPC-error rate, and business-error rate over a five-minute window, and then derives the corresponding error ratios. Its core logic is: The alert is triggered when service\_a receives more than 100 aggregate requests and either its RPC error rate exceeds 5\% or its business error rate exceeds 10\%.

This rule contains metric filters, derived ratios, a temporal query window, and nested AND/OR predicates. Although the emitted alert identifies the rule, service, and trigger time, it does not indicate which error branch caused the current firing event. It also omits the contributing source series, intermediate ratio values, and actual degradation onset. Therefore, a diagnosis system must evaluate the rule against runtime observations before determining the diagnostic metrics and analysis window.

% \begin{figure}
% \centering
% \begin{minipage}{0.95\linewidth}
% \begin{alertbox}[Service Error Rate Alert]
% \textbf{service:} service\_a\\
% \textbf{time:} 2026-05-20 10:32:00 UTC+8 \\
% \textbf{alert detection expression:}
% \begin{lstlisting}[style=alertCodeStyle]
% $total_key = "sum:request.rate{_service=service_a}"
% $rpc_err_key = "sum:request.rate{_service=service_a,_is_error=1}"
% $biz_err_key = "sum:request.rate{_service=service_a,_biz_error=1}"
% $total = q($total_key, "5m", "1m")
% $rpc_err = q($rpc_err_key, "5m", "1m")
% $biz_err = q($biz_err_key, "5m", "1m")
% $rpc_err_ratio = sum($rpc_err) / (sum($total) + 1e-8)
% $biz_err_ratio = sum($biz_err) / (sum($total) + 1e-8)
% warn = sum($total) > 100 &&
%        ($rpc_err_ratio > 0.05 || $biz_err_ratio > 0.1)
% \end{lstlisting}
% \vspace{-1.0em}
% \end{alertbox}
% \end{minipage}
% \caption{Service Error Rate Alert Rule}
% \label{fig:service-error-rate-alert}
% \end{figure}

\textbf{Motivation 1: Recovering hidden event semantics from executable rule knowledge.}
Existing RCA methods typically consume anomalies or alert events as observed inputs~\cite{yan2022cmmd}. MicroRCA starts after an SLO anomaly has been detected~\cite{wu2020microrca}; MicroRank starts from a detected latency issue and compares normal and anomalous traces~\cite{yu2021microrank}; DiagFusion consumes metric, log, and trace events from an established failure case~\cite{zhang2023robust}; and AlertRCA operates on alert events already emitted by an upstream anomaly detector~\cite{yu2024causality}. In contrast, a production alert rule encodes executable operational knowledge, including metric queries, transformations, temporal windows, and trigger predicates. However, an emitted alert event exposes only the outcome of one rule execution, rather than the internal semantics that produced it. In the example of Fig.~\ref{fig:hooker}, static parsing reveals three queries, two derived ratios, a five-minute query window, and a nested AND/OR predicate. Only by grounding this rule structure in runtime metrics can we identify the active traffic-protection and business-error branches, select the business-error ratio as the representative metric, and locate the degradation onset. This process transforms reusable rule knowledge into an event-specific \emph{alert analysis anchor}, providing the diagnostic inputs required by downstream diagnosis.

\textbf{Motivation 2: Discovering sparse propagation evidence in large, dynamic service topologies.}
A static dependency graph describes possible communication relationships rather than the alert-specific propagation that occurred at runtime. In  production, the two-hop dependency closure of an alerting microservice can contain hundreds of services and tens of thousands of metric curves, most of which are irrelevant to the current event. Meanwhile, metrics from different services may have varying sampling intervals and missing-data patterns, making their temporal states inherently heterogeneous. Failures may also propagate across multiple branches, causing secondary anomalies to outnumber signals close to the root cause. Existing methods control the search cost by traversing predefined call-level signals from a known anomalous service, pruning an already available trace topology, or invoking diagnostic tools for an identified anomalous cloud job~\cite{liu2021microhecl,ding2023tracediag,wang2024rcagent}. These assumptions do not hold for a DSL-triggered alert, whose execution reveals neither the effective anomalous metric nor an alert-specific propagation graph. Consequently, discovering a compact set of alert-associated services and metrics from this large, heterogeneous search space becomes a central knowledge-discovery problem for diagnosis.
\section{Methodology}
\label{sec:methodology}

% \begin{figure*}[t]
%   \centering
%   \includegraphics[width=0.9\textwidth]{figures/main.pdf}
%   \caption{System architecture of RuleDiag}
%   \label{fig:main}
% \end{figure*}

RuleDiag first extracts three main pieces of information from the received structured alert rule: the alert time, the alerted service, and the alert detection expression. The \emph{Feature-Guided Alert Grounding} (FGAG) module then identifies the metric that best represents the firing condition and locates the temporal context in which its degradation emerges. The \emph{Topology-Aware Heterogeneous Metric Association} (THMA) method determines whether a candidate metric is associated with the anchor metric by combining the state-change timing of the metrics with the propagation delay over the service topology. The \emph{Controlled Multi-Agent Investigation} (CMAI) module leverages this association to construct an alert-relevant anomaly propagation graph (ARG) for identifying alert-relevant services, conducts parallel service-level analyses, and aggregates evidence to reason toward ranked root-cause conclusions.

\subsection{Feature-Guided Alert Grounding}
\label{sec:feature-guided-grounding}

A rule-triggered alert does not directly specify which metric should drive diagnosis or how much temporal context is required. The firing condition may involve several raw and derived metrics, while a fixed short window can truncate the onset and a fixed long window can mix the current degradation with periodic behavior or earlier events. RuleDiag leverages DSL knowledge and jointly resolves key triggering metric identification and analysis window localization using two main analysis tools.

Before processing alerts, the grounding agent is configured with the documentation of the DSL used by monitoring system. The documentation provides prior knowledge of the DSL grammar, query and aggregation operators, label filtering, variable substitution, time-window semantics, and Boolean triggering conditions. Given an alert rule, the agent uses this prior to identify which expressions are executable metrics and how each expression contributes to the firing condition.

The resulting candidate set contains the raw metrics referenced by the rule and the metrics derived within the rule:
\begin{equation}
\label{eq:candidate-metrics}
  \mathcal{M}_R
  =
  \mathcal{M}_{\mathrm{raw}}
  \cup
  \mathcal{M}_{\mathrm{derived}}
\end{equation}
Derived metrics include aggregations, rates, arithmetic combinations, and ratios. Each candidate retains its query operators, label filters, aggregation semantics, and degradation direction. The monitoring backend executes the candidate expression and returns its observed time series, so the agent reasons over verifiable metric values rather than textual interpretation alone.

\begin{figure}[t]
  \centering
  \includegraphics[width=0.86\linewidth]{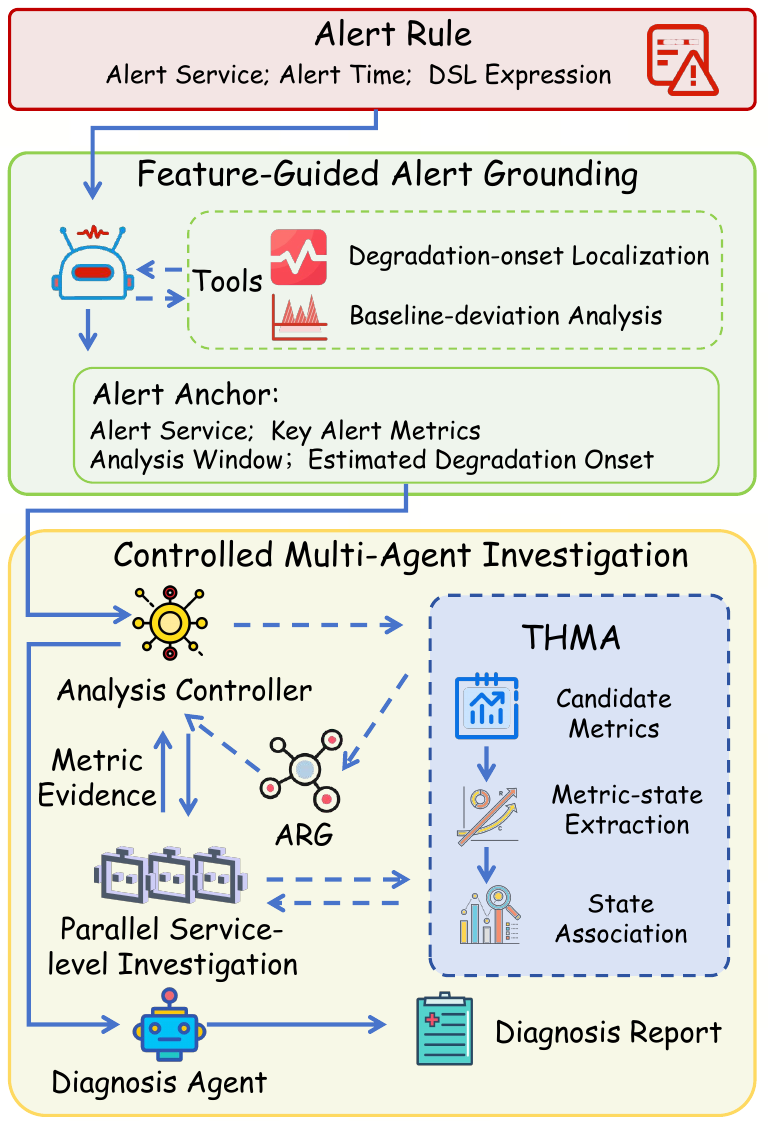}
  \caption{System architecture of RuleDiag. Given a structured alert rule, FGAG identifies the triggering metric and its degradation context, THMA associates heterogeneous metrics using temporal and topology evidence, and CMAI coordinates parallel service-level investigations to produce ranked root-cause conclusions.}
  \label{fig:main}
\end{figure}

\textbf{Degradation-onset localization.}
The first analysis tool localizes the onset of degradation. Let $t_a$ denote the alert firing time reported by the monitoring platform. For a candidate metric $m$ observed in a search window $W=[t_s,t_e]$, let $x_m(t)$ be its value at time $t$, and let $r_m\in\{+1,-1\}$ encode the degradation direction inferred from the rule: $+1$ for an increase and $-1$ for a decrease. For each candidate split $\tau$, we compare the median level before and after the split and retain only changes in the degradation direction. Here, $[z]_+=\max(z,0)$ is the positive-part operator. The selected onset is the split with the largest direction-consistent level shift:
\begin{equation}
\label{eq:onset-tool}
\begin{aligned}
  c_m(\tau;W)
  &=
  \left[
    r_m
    \left(
      \operatorname{med}_{t\in[\tau,t_e]} x_m(t)
      -
      \operatorname{med}_{t\in[t_s,\tau)} x_m(t)
    \right)
  \right]_+
  \\
  \hat{t}_0(m,W)
  &=
  \arg\max_{\tau\in W} c_m(\tau;W)
\end{aligned}
\end{equation}
The tool initializes $W$ around $t_a$, expands it backward when degradation is already present at the left boundary, and expands it forward when post-alert evolution is incomplete.

\textbf{Baseline-deviation analysis.}
The second analysis tool measures how far the post-onset state departs from a normal pre-alert baseline. Let $B$ be the pre-onset baseline interval, $b_m$ the baseline median, and $\operatorname{MAD}_B(m)$ the median absolute deviation in $B$. We scale MAD by $1.4826$, the Gaussian consistency factor $1/\Phi^{-1}(0.75)$, so that the scaled MAD estimates the standard deviation under normally distributed noise while retaining robustness to outliers. The positive-part operator again discards changes opposite to the degradation direction. For the post-onset interval $W_a=[\hat{t}_0,t_e]$, the robust direction-aware deviation is
\begin{equation}
\label{eq:deviation-tool}
  D(m,W)
  =
  \operatorname{med}_{t\in W_a}
  \left[
    \frac{
      r_m\bigl(x_m(t)-b_m\bigr)
    }{
      1.4826\,\operatorname{MAD}_B(m)+\epsilon
    }
  \right]_+
\end{equation}

% This normalization makes deviation scores comparable across candidates with different units and scales. The agent combines the onset tool's transition strength with the deviation tool's persistence evidence, while the rule semantics determine whether the observed behavior can actually satisfy the firing condition. If the tool-call budget is exhausted while several candidates remain plausible, RuleDiag uses the within-alert fallback score
% \begin{equation}
% \label{eq:grounding-score}
%   S_{\mathrm{ground}}(m)
%   =
%   0.7\,\widetilde{C}(m)
%   +
%   0.3\,\widetilde{D}(m)
% \end{equation}
% Here, $\widetilde{C}$ and $\widetilde{D}$ are the transition and deviation scores normalized over candidates from the same alert. The larger transition weight favors a degradation newly associated with the current alert. 

The agent returns $(s_0,m_0,W^*,t_0^*)$ and forms the alert anchor $\mathcal{A}_0$, which consists of the alerted service, selected alert metric, analysis window, and estimated degradation onset. This anchor is retained throughout the subsequent investigation.

\subsection{Topology-Aware Heterogeneous Metric Association}
\label{sec:topology-association}

THMA determines whether a candidate metric and the alert anchor metric $m_0$ exhibit associated state changes. We do not compare their raw values because business metrics can have different units, scales, sampling intervals, and missing observations. Instead, RuleDiag compares when the two metrics change state and checks whether those changes overlap within the propagation range permitted by the service topology.

\textbf{Metric-state extraction.}
A metric state change means that a metric moves from one locally stable state to another, such as latency changing from a stable low level to a sustained high level. RuleDiag uses PELT~\cite{killick2012optimal} to detect such changes in the original metric sequence. If no reliable state change is found, PELT is applied to the first-order difference sequence to capture changes in trend. If neither representation produces a reliable change, the metric is treated as having no state association evidence.

Let $W_m=[t_s^m,t_e^m]$ denote the observation window of metric $m$, and let $T_m=\{t_i^m\}_{i=1}^{n_m}$ be its observation timestamps within $W_m$, indexed in temporal order. Let $\mathcal{K}_m$ be the change indices returned by PELT. A change associated with index $k$ may occur after the preceding observation and no later than the current one; RuleDiag therefore represents its possible occurrence time as
\begin{equation}
\label{eq:change-interval}
I_k^m = [t_{k-1}^m,t_k^m]
\end{equation}

The resulting set of state-change intervals is

\begin{equation}
\label{eq:state-change-interval-set}
\mathcal{I}_m
=
\{\,I_k^m \mid k\in\mathcal{K}_m\,\}
\end{equation}

When PELT is applied to the first-order difference sequence, each difference is aligned with the same pair of adjacent observations, so its detected change is mapped to the corresponding interval $[t_{k-1}^m,t_k^m]$. The interval width is determined by the local observation gap rather than by a manually chosen tolerance: sparse sampling or missing observations naturally produce wider intervals, while dense sampling produces narrower ones. This construction does not assume an exact transition time; it explicitly bounds sampling uncertainty and enables metrics with different sampling rates to be compared without resampling, interpolation, or synthetic observations.

\textbf{Topology-constrained state association.}
Let $\mathcal{I}_m$ and $\mathcal{I}_{m_0}$ denote the state-change intervals of candidate metric $m$ and anchor metric $m_0$, respectively. For a topology path $p_s$ from the candidate service to the alerted service, let $L=|p_s|$ denote the number of dependency hops. RuleDiag defines the allowable change-point tolerance as
\begin{equation}
\label{eq:hop-aware-tolerance}
  \Omega(L)
  =
  \tau_{\max}\left(1-\exp(-\alpha L)\right)
\end{equation}
where $\alpha>0$ controls the growth rate and $\tau_{\max}$ is the upper bound of the tolerance. Thus, $\Omega(0)=0$, and the allowable tolerance increases monotonically with the topology distance while remaining bounded by $\tau_{\max}$.

For a candidate change interval $I=[l_I,u_I]\in\mathcal{I}_m$ and an anchor change interval $J=[l_J,u_J]\in\mathcal{I}_{m_0}$, we define their directional temporal gap as
\begin{equation}
\label{eq:directional-gap}
  d_{\mathrm{right}}(I,J)
  =
  \max\left(0,l_J-u_I\right)
\end{equation}
The candidate metric is associated with the anchor metric only if the candidate change is observed no later than the anchor change and their directional gap does not exceed the tolerance allowed by the topology path:
\begin{equation}
\label{eq:topology-association}
\begin{aligned}
R_T(m,m_0\mid p_s)
=
\mathbb{I}\Bigl[
  &\exists I\in\mathcal{I}_m,\,
  J\in\mathcal{I}_{m_0}:\\
  &u_I\leq u_J
  \,\land\,
  d_{\mathrm{right}}(I,J)\leq\Omega(|p_s|)
\Bigr]
\end{aligned}
\end{equation}
Equivalently, the forward-expanded candidate interval
$I\oplus\Omega(|p_s|)=[l_I,u_I+\Omega(|p_s|)]$
must overlap the anchor interval $J$ under the explicit direction constraint $u_I\leq u_J$.

Here, $R_T\in\{0,1\}$ is an association indicator rather than a continuous similarity score. A value of one indicates that the candidate metric changes no later than the anchor metric and that their change intervals can be matched within the hop-aware tolerance. Otherwise, the metrics are treated as unassociated. The method therefore reduces heterogeneous metric association to a directional state-overlap decision constrained by topology distance.

\subsection{Controlled Multi-Agent Investigation}
RuleDiag organizes multi-agent investigation as a controlled three-stage process. It first constructs an alert-relevant anomaly propagation subgraph by expanding from the alerted service and retaining topology branches whose golden metrics are associated with the alert anchor metric. The retained services are then investigated in parallel, where service analysis agents asynchronously retrieve and analyze anchor-associated local metrics to obtain metric-level evidence. As shown in Fig.~\ref{fig:main}, when all investigations have completed or the global deadline is reached, the Diagnosis Agent synchronizes the available findings and jointly reasons over the alert anchor, propagation graph, and cross-service evidence to produce the final diagnosis. This process reduces both service-level topology noise and metric noise.
% \begin{figure}
%   \centering
%   \includegraphics[width=1\linewidth]{figures/agents.pdf}
%   \caption{Controlled Multi-Agent Investigation Process}
%   \label{fig:agents_process}
% \end{figure}

\textbf{Alert-relevant anomaly propagation graph(ARG) construction.}
We design an Analysis Controller that recovers an alert-relevant anomaly propagation graph before dispatching detailed service-level investigations. Starting from the alerted service $s_a$ in alert anchor $\mathcal{A}_0$, the controller retrieves its runtime upstream and downstream dependencies through service interfaces and expands them hop by hop. For each neighboring service $u$, the controller queries a small set of golden metrics $\mathcal{M}^{G}_u$, including request volume, success rate, and latency. These metrics directly reflect whether the service is correctly handling its workload. The controller applies THMA to determine whether at least one golden metric of $u$ exhibits a topology-compatible state change with anchor metric $m_0$ along dependency path $p_u$:
\begin{equation}
\label{eq:service-score}
  S_{\mathrm{svc}}(u\mid\mathcal{A}_0,p_u)
  =
  \max_{m\in\mathcal{M}^{G}_u}
  R_T(m,m_0\mid p_u)
\end{equation}
Because $R_T$ is binary, $S_{\mathrm{svc}}=1$ indicates that service $u$ contains at least one golden metric associated with the alert anchor metrics. Such a service is retained as an alert-relevant anomalous service, and the controller continues the expansion through its upstream and downstream interfaces. Services without associated golden metrics are pruned before detailed service-level analysis.

Let $\mathcal{G}_{A}=(\mathcal{V}_{A},\mathcal{E}_{A})$ denote the recovered alert-relevant anomaly propagation graph. Its node set $\mathcal{V}_{A}$ contains the alerted service and all services retained by THMA, while its edge set $\mathcal{E}_{A}$ contains the topology edges compatible with the observed state propagation. Starting with $\mathcal{V}_{A}^{(0)}=\mathcal{F}^{(0)}=\{s_a\}$, the controller evaluates the runtime upstream and downstream neighbors $\mathcal{N}^{\pm}(v)$ of every service $v$ in frontier $\mathcal{F}^{(r)}$. Services satisfying $S_{\mathrm{svc}}=1$ and their corresponding edges are added to $\mathcal{G}_{A}$, and previously unvisited retained services form the next frontier $\mathcal{F}^{(r+1)}$.

When a service is reached through multiple valid paths, RuleDiag analyzes it only once but retains all THMA-compatible edges in $\mathcal{G}_{A}$ to preserve the branching propagation structure. The shortest valid path is recorded as its canonical analysis path $p_u^*$. The controller terminates graph expansion when the frontier becomes empty or the predefined depth budget is exhausted. The resulting graph preserves the alert-relevant propagation structure while excluding services whose golden metrics are unrelated to the current alert.

\textbf{Parallel service-level investigation.}
After constructing $\mathcal{G}_{A}$, the Analysis Controller places every candidate service $u\in\mathcal{V}_{A}$, together with its canonical path $p_u^*$, into investigation queue $\mathcal{Q}_{A}$. Subject to the concurrency budget, queued services are dispatched in parallel to service analysis agents. Each agent receives a bounded context containing the original alert anchor $\mathcal{A}_0$, the target service $u$, its canonical dependency path $p_u^*$, and its executable local metrics $\mathcal{M}_u$. The original anchor remains fixed throughout all service-level analyses.

Within its assigned service, a service analysis agent applies THMA again to recall local metrics whose state changes are associated with anchor metric $m_0$ along $p_u^*$:
\begin{equation}
\label{eq:local-associated-metrics}
  \mathcal{M}^{\mathrm{assoc}}_u
  =
  \left\{
    m\in\mathcal{M}_u
    \mid
    R_T(m,m_0\mid p_u^*)=1
  \right\}
\end{equation}
The agent then analyzes the recalled metrics and returns a structured finding $\mathcal{Z}_u=(\mathcal{M}^{\mathrm{sus}}_u,\mathcal{E}^{+}_u,\mathcal{E}^{-}_u)$, where $\mathcal{M}^{\mathrm{sus}}_u\subseteq\mathcal{M}^{\mathrm{assoc}}_u$ contains suspicious local metrics, and $\mathcal{E}^{+}_u$ and $\mathcal{E}^{-}_u$ denote supporting and contradicting evidence, respectively. Service analysis agents neither expand the service topology nor make the global diagnosis. Their responsibility is limited to analyzing evidence from anchor-associated metrics within the assigned service.

\textbf{Asynchronous metric evidence collection and synchronized diagnosis.}
Service analysis agents execute independently and return their findings asynchronously, avoiding a round-level barrier imposed by the slowest agent. The Analysis Controller tracks queued, running, completed, and timed-out tasks and forwards each completed finding to the Diagnosis Agent. If $\mathcal{C}(t)$ denotes the services whose analyses have completed by time $t$, the set of findings available to the Diagnosis Agent is
\begin{equation}
\label{eq:available-findings}
  \mathcal{Z}(t)
  =
  \left\{
    (u,p_u^*,\mathcal{Z}_u)
    \mid
    u\in\mathcal{C}(t)
  \right\}
\end{equation}
The Diagnosis Agent incrementally organizes $\mathcal{Z}(t)$ without finalizing the root-cause ranking from an incomplete result set.

Final cross-service reasoning is triggered when all queued services have completed or the parallel service-level investigation deadline $T_{\max}$ is reached. Given the real-time requirement of alert diagnosis, the  deadline $T_{\max}$ is configured as 3 minutes. Once all individual services have been fully analyzed, the Diagnosis Agent performs joint reasoning over the alert anchor, the recovered anomaly propagation graph, the dependency paths, and the available service-level findings, and generates the final diagnostic report.

If the deadline is reached before Parallel service-level investigation complete, the missing findings are recorded as unavailable evidence rather than negative evidence. The Diagnosis Agent finally produces a diagnostic report containing the top three root-cause candidates and the corresponding cross-service evidence chains.
\section{Evaluation}
\label{sec:evaluation}

We evaluate RuleDiag to answer three questions. 

\textbf{RQ1}: How does RuleDiag compare with existing methods?

\textbf{RQ2}: How does each component affect RuleDiag's performance?

\textbf{RQ3}: How well does RuleDiag support OCEs in real-time production diagnosis?

\subsection{Experimental Setup}
\label{sec:experimental-setup}

\textbf{Dataset and ground truth.}
We evaluate RuleDiag on 318 alerts collected from multiple business scenarios, and the dataset is summarized in Table~\ref{tab:dataset-coverage}. 
\begin{table}
  \caption{Distribution of production alerts and alert rules across business scenarios} 
  \label{tab:dataset-coverage}
  \centering
  \begin{tabular}{lrrr}
    \toprule
    Business scenario & Alerts & Ratio & Alert rules \\
    \midrule
    Live streaming                & 87 & 27.4\% & 75 \\
    Moderation and content safety & 52 & 16.4\% & 44 \\
    Account                       & 38 & 11.9\% & 23 \\
    Messaging and social services & 37 & 11.6\% & 27 \\
    Comment                       & 32 & 10.1\% & 20 \\
    Video and publishing          & 22 &  6.9\% & 18 \\
    Search and discovery          & 17 &  5.3\% & 12 \\
    Others                        & 33 & 10.4\% & 25 \\
    \midrule
    \textbf{Total} & \textbf{318} & \textbf{100.0\%} & \textbf{244} \\
    \bottomrule
  \end{tabular}
\end{table}
Each case contains the alert rule, frozen metrics, dependency information, and the tool outputs available at diagnosis time. The ground truth is the post-resolution root cause confirmed by the responsible on-call engineers. All production cases were processed under the organization’s data-governance and access-control policies. Before being used for evaluation, service identifiers, business identifiers, metric labels, topology identifiers, and incident-specific metadata were anonymized or normalized.

\textbf{Baselines.}
We compare RuleDiag with four representative LLM reasoning frameworks. CoT asks the model to decompose the diagnosis into intermediate reasoning steps but does not provide an explicit mechanism for controlling evidence acquisition\cite{wei2022chain}. ReAct interleaves reasoning with tool calls and can retrieve evidence iteratively\cite{yao2022react}. Reflexion extends ReAct with self-critique and revision\cite{shinn2023reflexion}. RCAgent is an autonomous tool-augmented agent framework designed for cloud root-cause analysis\cite{wang2024rcagent}. These baselines cover increasingly capable agentic workflows while exposing the effect of RuleDiag's domain-specific grounding, heterogeneous evidence analysis, and topology-bounded orchestration. 
\textbf{Metrics.}
Following the evaluation protocols commonly adopted by recent RCA benchmarks and systems~\cite{pham2025rcaeval,xu2025openrca,jiang2026krca}, we report Acc@1 and Acc@3. Acc@1 measures whether the highest-ranked diagnosis matches the confirmed root cause, whereas Acc@3 measures whether the confirmed root cause appears among the top three candidates. We also report the average end-to-end diagnosis time per case, measured from receipt of the alert context to generation of the final report.

\textbf{Implementation.}
RuleDiag uses the same production interfaces described in Section~\ref{sec:methodology}. The Feature-Guided Alert Grounding Agent recovers the active alert branch, contributing metrics, and event-specific analysis window. The heterogeneous analyzer preserves missing observations and prioritizes topology-compatible change-point evidence. The topology-guided controller bounds recursion, concurrency, tool usage, and context growth. We evaluate two seed models, Gemini 3.5 Flash and GPT-5.4, to test whether the workflow remains effective across different foundation models.

\subsection{RQ1: Overall Performance}

\begin{table}[tbp]
  \centering
  \caption{Overall performance on real production alerts}
  \label{tab:overall-performance}
  \setlength{\tabcolsep}{4pt}
  \resizebox{\linewidth}{!}{
  \begin{tabular}{llccc}
    \toprule
    Seed Model & Method & Acc@1 & Acc@3 & Avg. Time (s) \\
    \midrule
    \multirow{5}{*}{\shortstack{Gemini 3.5\\Flash}}
      & CoT\cite{wei2022chain}                 & 0.220 & 0.289 & 27.8  \\
      & ReAct\cite{yao2022react}               & 0.440 & 0.509 & 111.2 \\
      & Reflexion\cite{shinn2023reflexion}          & 0.491 & 0.531 & 196.9 \\
      & RCAgent\cite{wang2024rcagent}          & 0.579 & 0.660 & 231.2 \\
      & \textbf{RuleDiag}   & \textbf{0.802} & \textbf{0.906} & \textbf{89.3} \\
    \midrule
    \multirow{5}{*}{GPT-5.4}
      & CoT                 & 0.239 & 0.270 & 51.6  \\
      & ReAct               & 0.469 & 0.519 & 238.4 \\
      & Reflexion           & 0.629 & 0.679 & 379.9 \\
      & RCAgent & 0.679 & 0.761 & 453.7 \\
      & \textbf{RuleDiag}   & \textbf{0.855} & \textbf{0.925} & \textbf{164.7} \\
    \bottomrule
  \end{tabular}
  }
\end{table}

Table~\ref{tab:overall-performance} shows that RuleDiag achieves the highest Acc@1 and Acc@3 under both backbone models. With Gemini 3.5 Flash, it reaches 0.802 and 0.906, exceeding RCAgent by 22.3 and 24.6 percentage points, respectively. With GPT-5.4, it reaches 0.855 and 0.925, improving over RCAgent by 17.6 and 16.4 points. RuleDiag is also faster than all tool-augmented baselines, demonstrating that its accuracy gains do not rely on longer investigations.

CoT performs a single reasoning pass and is mainly effective for simple incidents with short propagation paths and relevant evidence already present. ReAct can retrieve additional evidence, but its unconstrained exploration tends to follow propagated symptoms across dependent services, expanding the context until discriminative evidence is diluted or truncated. Reflexion improves accuracy by revising earlier hypotheses, but its additional reasoning rounds substantially increase latency. RCAgent further improves baseline accuracy through autonomous tool use, yet incurs the highest latency under both backbones.

In contrast, RuleDiag analyzes the alert rule to recover the event-specific triggering metric and diagnostic window, providing a more accurate investigation entry point. It prioritizes high-value suspicious services at each frontier, explores candidate services in parallel, and aggregates their evidence for global reasoning. This design controls context growth while increasing effective context capacity, yielding a better accuracy--latency trade-off. The remaining failures mainly involve concurrent anomalies whose true origins are difficult to distinguish from highly correlated affected services.

\label{sec:rq1}

\subsection{RQ2: Ablation Study}
\label{sec:rq2}

To validate the necessity of the key design choices in RuleDiag, we conduct an ablation study by removing one component at a time while keeping the rest of the system unchanged. In \emph{w/o FGAG}, we bypass runtime rule interpretation and analyze all initial query metrics within a fixed one-hour window. In \emph{w/o THMA}, heterogeneous metrics data are directly imputed and then analyzed for correlation using the Pearson correlation coefficient during subsequent inference. In \emph{w/o CMAI}, topology-guided parallel exploration is replaced with a single-agent diagnostic process. The results are reported in Table~\ref{tab:ablation}.

Without rule grounding, RuleDiag cannot identify the active rule branch or establish an event-specific analysis scope, leaving irrelevant rule inputs in the evidence set. This causes the largest accuracy degradation. Without heterogeneity analysis, the system may misidentify metrics corrupted by interpolation noise as reliable evidence, leading to consistent drops in both Acc@1 and Acc@3 with little change in latency. Without topology-guided multi-agent collaboration, a single agent must analyze high-value anomalous services sequentially and synthesize heterogeneous evidence within one context, reducing the usable context capacity and substantially increasing latency. These results demonstrate that rule grounding primarily reduces input ambiguity, heterogeneity analysis improves evidence reliability, and topology-guided multi-agent collaboration is essential for both diagnostic accuracy and execution efficiency.

\begin{table}
  \centering
  \caption{Ablation study of RuleDiag. FGAG: Feature-Guided Alert Grounding; THMA: Topology-Aware Heterogeneous Metric Association; CMAI: Controlled Multi-Agent Investigation.}
  \label{tab:ablation}
  \setlength{\tabcolsep}{3pt}
  \resizebox{\columnwidth}{!}{%
  \small
  \begin{tabular}{llccc}
    \toprule
    Seed Model & Method & Acc@1 & Acc@3 & Avg. Time (s) \\
    \midrule
    \multirow{5}{*}{\shortstack{Gemini 3.5\\Flash}}
      & \textbf{RuleDiag}                   & \textbf{0.802} & \textbf{0.906} & \textbf{89.3} \\
      & w/o FGAG                            & 0.629 & 0.657 & 71.6  \\
      & w/o THMA          & 0.739 & 0.830 & 85.6  \\
      & w/o CMAI                            & 0.714 & 0.780 & 121.7 \\
    \midrule
    \multirow{5}{*}{GPT-5.4}
      & \textbf{RuleDiag}                   & \textbf{0.855} & \textbf{0.925} & \textbf{164.7} \\
      & w/o FGAG                            & 0.657 & 0.698 & 124.9 \\
      & w/o THMA          & 0.752 & 0.874 & 173.2 \\
      & w/o CMAI                            & 0.777 & 0.821 & 287.4 \\
    \bottomrule
  \end{tabular}%
  }
\end{table}

\subsection{RQ3: Usability for OCEs}
\label{sec:usability}

\begin{figure}[t]
  \centering  \includegraphics[width=0.9\linewidth]{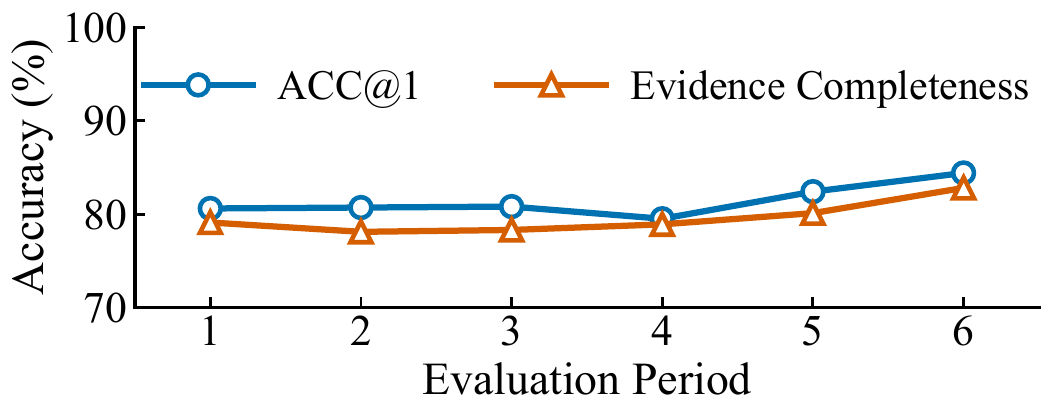}
  \caption{Biweekly evaluation of RuleDiag over six consecutive periods during its three-month production deployment.}
  \label{fig:production-effectiveness}
\end{figure}

Following the online deployment of RuleDiag, we continuously monitored its performance in production for three months and conducted an effectiveness evaluation every two weeks, resulting in six consecutive evaluation periods. During this deployment, RuleDiag processed up to several thousand alert events in each two-week period. We evaluated the resulting diagnostic reports from two complementary perspectives. Diagnostic accuracy, reported as the recalculated Acc@1, measures whether the top-ranked root cause agrees with the conclusion confirmed by on-call engineers. Evidence completeness measures whether the report contains sufficient metric, temporal, and dependency evidence to support its conclusion. The aggregated evaluation results are shown in Fig.~\ref{fig:production-effectiveness}.

RuleDiag maintained stable effectiveness throughout the three-month deployment despite continuously changing alert traffic and service environments. Across the six evaluation periods, the recalculated Acc@1 remained between approximately 79.5\% and 84.3\%, while evidence completeness remained between approximately 78.0\% and 82.6\%. Both metrics were stable during the first four periods and improved in the final two periods, rather than degrading as the number and diversity of processed alerts increased. In the sixth period, RuleDiag achieved its highest recalculated Acc@1 and evidence-completeness scores. These results indicate that the system's diagnostic quality is not limited to a one-time offline evaluation: it remains stable under production workloads of up to thousands of alert events every two weeks and generalizes across evolving business rules and service dependency structures.

\section{RuleDiag in Production}
\label{sec:production}

RuleDiag has been deployed in a multi-business microservice environment as an assistant for on-call diagnosis. It receives alert metadata, including the alert DSL, trigger time, and alerted service, and returns ranked root-cause candidates and an auditable evidence chain. RuleDiag does not execute mitigation actions. On-call engineers(OCEs) retain final authority because production evidence can be incomplete and multiple services may fail concurrently.

\subsection{Production Architecture}
\label{sec:production-architecture}

\begin{figure}
  \centering
  \includegraphics[width=1\linewidth]{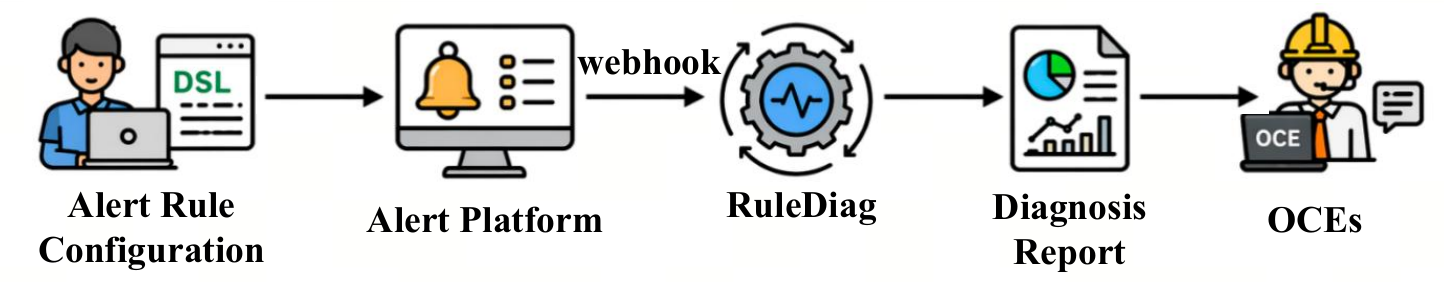}
  \caption{Deployment Architecture of RuleDiag}
  \label{fig:deployment}
\end{figure}

As shown in Fig.~\ref{fig:deployment}, The production deployment follows an alert-driven pipeline. Business teams first configure alert rules for their services. When these rules are triggered, alert events are sent to a centralized monitoring platform. After alert noise reduction, the platform retains the events requiring further handling and invokes RuleDiag with the corresponding alert metadata. RuleDiag analyzes each event through the workflow described in Section~\ref{sec:methodology}. The resulting diagnostic report is delivered to the responsible on-call engineer through the existing alert-handling workflow.

\subsection{Case Study}
\label{sec:case-study}

We examine an anonymized alert for \textit{service\_a}, triggered when request volume exceeds 100 and either the RPC-error ratio exceeds 5\% or the business-error ratio exceeds 10\%. Runtime grounding identified the business-error branch as active and the RPC-error branch as inactive, selecting the business-error ratio as the representative metric. Although the rule queried only the five-to-one-minute interval before firing, backward expansion located a stable degradation onset about 80 minutes earlier. RuleDiag thus fixed the alert anchor $\mathcal{A}_0$, consisting of the alerted service, representative metric, expanded window, and degradation onset. This anchor remained unchanged throughout the investigation.

From $\mathcal{A}_0$, the controller expanded runtime dependencies and used THMA to recover the alert-relevant anomaly propagation graph $\mathcal{G}_A$, retaining services whose metric changes aligned with the anchor after accounting for path-dependent propagation delays. It kept \textit{service\_b} and \textit{service\_c}, pruned unrelated neighbors, and reached \textit{service\_r}, recording $p_b^*$, $p_c^*$, and $p_r^*$ as their canonical analysis paths. Parallel service analyses then returned the structured findings $\mathcal{Z}_b$, $\mathcal{Z}_c$, and $\mathcal{Z}_r$, containing supporting and contradicting evidence. The Diagnosis Agent ranked \textit{service\_r} Top-1 because an instance-level anomaly preceded the changes in intermediate services and explained the business errors at \textit{service\_a}. The resulting propagation path classified \textit{service\_b} and \textit{service\_c} as intermediates and \textit{service\_a} as affected, yielding an auditable diagnosis with constrained exploration.

\subsection{Lessons Learned}
\label{sec:lessons-learned}
Our deployment yields three lessons:

\textbf{Prompts and tools must co-evolve under operational observability.}
Logging prompt versions, tool arguments, latency, failures, and intermediate evidence helped distinguish reasoning errors from tool or data failures and guided continuous refinement.

\textbf{More agents do not monotonically improve diagnosis.}
Additional agents increase compute and query pressure while introducing independent failure points. We therefore repeatedly tuned the concurrency and agent-count caps to balance investigation coverage with latency and stability.

\textbf{Production utility is driven by Top-1 root cause accuracy.}
Through real-world feedback from on-call engineers(Section~\ref{sec:usability}), we observed that within the limited diagnostic time window, they almost exclusively focus on the Top-1 root cause and primarily act on the first diagnosis result, making Acc@1 more practically meaningful than candidate recall alone. We therefore concentrate our optimization efforts on the accuracy of the Top-1 root cause.

\section{Discussion}
\label{sec:discussion}
Although the alert-rule expressions processed by RuleDiag are written in the alert DSL, which was developed by extending the open-source Bosun language~\cite{208956}, RuleDiag does not depend on this specific syntax. Alert DSLs generally encode similar operational primitives. RuleDiag achieves generality through knowledge-guided LLM reasoning. The grounding agent receives documentation for the target DSL and combines it with runtime observations to identify executable metric expressions, expression dependencies, and the active trigger branch. Applying RuleDiag to another DSL therefore primarily requires the corresponding language documentation and access to its monitoring backend, while THMA and the controlled multi-agent investigation remain unchanged. RuleDiag can thus diagnose alerts expressed in different DSLs without redesigning or introducing additional adaptation components.

\section{Related Work}
\label{sec:related-work}

\subsection{Microservice Root-Cause Analysis}
Microservice RCA localizes failures using call graphs, metrics, traces, and structural priors~\cite{wu2020microrca,liu2021microhecl,ding2023tracediag,yu2021microrank}. Other methods learn causal dependencies~\cite{liang2026metarca,li2022causal,wang2023incremental}, fuse multimodal signals~\cite{zhang2023robust,zhang2021cloudrca}, or adapt pipelines to production infrastructure~\cite{dong2025evolution}. AlertRCA diagnoses emitted alert events~\cite{yu2024causality}, whereas LogPilot interprets alert definitions for log retrieval~\cite{jiang2025logpilot}. Metric-level methods select incident-related observations through correlation or propagation~\cite{wu2021identifying}, and mTAN models irregularly sampled, partially observed series~\cite{shukla2021multi}. These methods generally assume that the anomalous input or event is already known. RuleDiag instead recovers the active evidence, alerted entity, and degradation window from a compositional alert rule and its runtime values, then aligns alert-relevant metrics before topology-level RCA.

\subsection{LLM-Based and Multi-Agent Diagnosis} 
LLM-based systems learn from historical incidents, reason over operational evidence, or invoke diagnostic tools~\cite{chen2024automatic,roy2024exploring,xu2025openrca,xie2026foundroot,wang2024rcagent}. ReAct and Reflexion combine reasoning, tools, and feedback~\cite{yao2022react,shinn2023reflexion}, while microservice systems organize diagnosis through workflows or collaborating agents~\cite{pei2025flow,zhang2024mabc}. Other work limits structural search through graph pruning~\cite{liu2021microhecl,ding2023tracediag,wang2023root}; Flow-of-Action uses SOP-guided actions and stopping control~\cite{pei2025flow}, AGORA standardizes graph-based orchestration and evaluation~\cite{zhang2025unifying}, and KRCA combines structural priors with agentic verification~\cite{jiang2026krca}. Staged and explainable RCA pipelines have also been explored in other domains~\cite{hao2022three}. RuleDiag complements these systems by grounding executable alert rules into an event-specific anchor and coupling it with bounded, evidence-supported topology exploration.

% In the main KDD manuscript, use:
% \bibliographystyle{ACM-Reference-Format}
% \bibliography{related_work}

\section{Conclusion}
\label{sec:concl}

In this paper, we present RuleDiag, an end-to-end multi-agent framework for diagnosing microservice alerts defined by complex business alert DSLs. RuleDiag first grounds each alert rule against runtime observations to identify the active triggering metric and event-specific analysis window. Then, a controlled multi-agent framework applies Topology-Aware Heterogeneous Metric Association (THMA) to reconstruct the anomalous propagation subgraph, enabling parallel investigation of suspicious services and aggregation of cross-service evidence for root-cause inference. Experiments on 318 real-world production alerts show that RuleDiag outperforms general-purpose agent baselines, achieving an Acc@1 of 0.855 and an Acc@3 of 0.925. Moreover, RuleDiag has been deployed in production environment for three months with Acc@1 reaching 84.3\%, while substantially reducing the troubleshooting effort of OCEs.

\bibliographystyle{ACM-Reference-Format}
\bibliography{references}

\end{document}